\documentclass[aps,physrev,reprint,longbibliography,superscriptaddress]{revtex4-2}

\usepackage{amsmath,amssymb,bm}
\usepackage{amsthm}
\usepackage{booktabs}
\usepackage[hidelinks,hypertexnames=false]{hyperref}
\usepackage{microtype}
\usepackage{tikz}
\usetikzlibrary{arrows.meta,positioning,fit}
\usepackage{xcolor}

\newtheorem{theorem}{Theorem}
\newtheorem{proposition}{Proposition}

\begin{document}

\title{Exact classical baselines for QUBO-based multi-scattering radio-propagation path search}
\author{Hiroshi Ueda}
\email{ueda.hiroshi.qiqb@osaka-u.ac.jp}
\affiliation{Center for Quantum Information and Quantum Biology, The University of Osaka, Toyonaka, Osaka 560-8531, Japan}
\affiliation{Computational Materials Science Research Team, RIKEN Center for Computational Science (R-CCS), Kobe, Hyogo 650-0047, Japan}
\author{Shun Seo}
\affiliation{SoftBank Corp., Tokyo 105-7529, Japan}
\author{Satoyuki Tsukano}
\affiliation{Center for Quantum Information and Quantum Biology, The University of Osaka, Toyonaka, Osaka 560-8531, Japan}
\author{Shohei Miyakoshi}
\affiliation{Center for Quantum Information and Quantum Biology, The University of Osaka, Toyonaka, Osaka 560-8531, Japan}
\affiliation{Computational Materials Science Research Team, RIKEN Center for Computational Science (R-CCS), Kobe, Hyogo 650-0047, Japan}
\date{Version v0.35, October 22, 2026}

\begin{abstract}
Binary encodings can obscure the classical structure of quantum-optimization
benchmarks.  We construct and validate exact finite-memory dynamic programs
for the constrained path-selection problems underlying published pairwise and
direction-dependent propagation-QUBO formulations.  The pairwise model requires
only the current scattering object as its state, whereas the direction-dependent
model requires the ordered pair of the two most recent objects.  With explicit local loss tables, the dense-case bound for finding a single
best path is linear in the scattering count and quadratic or cubic in the
candidate-object count, respectively, despite exponentially many complete
sequences.  The same construction gives
exact ranked paths and enforces local constraints without penalties.  One-hot,
higher-order, and quadratized binary encodings change representation resources
but not this classical baseline for the same constrained problem.  The result
provides a problem-specific comparator for quantum annealing, the quantum
approximate optimization algorithm, and other optimizers using these encodings.
The comparison separates the classical complexity of the application from
resources introduced by its binary encoding.
\end{abstract}

\maketitle

\section{Introduction}

Quantum optimization commonly starts by mapping application variables to a
quadratic unconstrained binary optimization (QUBO) problem or an Ising
Hamiltonian.  Quantum annealing and the quantum approximate optimization
algorithm (QAOA) use such cost Hamiltonians in different computational
architectures \cite{Blekos2024QAOA,DiezValle2026QAQAOA,Glos2022SpaceEff}.
In either case, the size and density of the binary encoding need not reflect
the difficulty of the original problem.  One-hot penalties
can create dense intra-variable couplings, and quadratization can introduce
auxiliary variables \cite{Chancellor2019,BorosHammer2002}.  A meaningful
comparison must also consider classical algorithms that exploit the natural
variables and structure of the application \cite{Koch2026QOBLIB}.

Path optimization illustrates this distinction.  Although the number of
complete paths can grow exponentially with path length, prefixes reaching the
same state have identical future options when costs and constraints depend
only on a fixed amount of recent history.  Bellman dynamic programming (DP) then operates on
the finite-memory states and transitions rather than enumerating complete
paths \cite{Bellman1954DP}.  This is standard shortest-path and variable-elimination structure
\cite{Winter2002,Dechter1999}, which a binary encoding can obscure.

\begin{figure}[t]
\centering
\begin{tikzpicture}[x=1cm,y=1cm,
  flowbox/.style={draw=black!22,rounded corners=2pt,fill=black!1,
    minimum width=2.83cm,minimum height=0.79cm,align=center,
    font=\footnotesize,inner sep=2pt},
  arrowline/.style={-{Latex[length=1.65mm]},gray!70,line width=0.55pt}]
\node[flowbox] (map) at (1.48,4.35) {Map / geometry\\and material data};
\node[flowbox] (loss) at (1.48,3.22) {Local propagation\\loss data};
\node[flowbox,draw=teal!65!black,fill=teal!9,text=teal!40!black,
  font=\footnotesize\bfseries] (select) at (1.48,2.09)
  {Discrete structure-\\sequence selection};
\node[flowbox] (rt) at (1.48,0.96) {Geometrical ray\\validation / RT};
\draw[arrowline] (map.south) -- (loss.north);
\draw[arrowline] (loss.south) -- (select.north);
\draw[arrowline] (select.south) -- (rt.north);
\fill[teal!2] (3.28,1.63) rectangle (8.25,4.66);
\draw[rounded corners=3pt,teal!62!black,line width=0.8pt]
  (3.28,1.63) rectangle (8.25,4.66);
\draw[teal!45,line width=0.5pt] (3.54,4.12) -- (7.97,4.12);
\node[anchor=west,font=\footnotesize\bfseries,text=teal!35!black] at (3.53,4.38)
  {Solvers for this stage};
\node[anchor=west,font=\scriptsize\bfseries] at (3.53,3.86)
  {$\bullet$\ Published method};
\node[anchor=west,font=\scriptsize] at (3.75,3.55)
  {one-hot QUBO + penalties};
\node[anchor=west,font=\scriptsize] at (3.75,3.30)
  {annealing-based search};
\node[anchor=west,font=\scriptsize\bfseries] at (3.53,2.91)
  {$\bullet$\ This work};
\node[anchor=west,font=\scriptsize] at (3.75,2.60)
  {exact finite-memory DP};
\node[anchor=west,font=\scriptsize] at (3.75,2.32)
  {pairwise: $O(RM^2)$};
\node[anchor=west,font=\scriptsize] at (3.75,2.04)
  {directional: $O(RM^3)$};
\draw[teal!62!black,line width=0.7pt] (select.east) -- (3.28,2.09);
\end{tikzpicture}
\caption{Scope of the exact DP within the propagation workflow.
The highlighted discrete sequence-selection stage is compared with the
published one-hot QUBO and annealing-oriented approach; local loss-data
construction and subsequent geometrical ray validation/RT remain separate
\cite{InitialPatent2022,ClusterRayPatent2025}. The cited 2022 NTT example used
\emph{classical} simulated annealing \cite{NTT2022}. The indicated dense bounds apply to finding one
optimal sequence using supplied local costs; they do not include computing
those costs or performing full ray tracing.}
\label{fig:scope}
\end{figure}
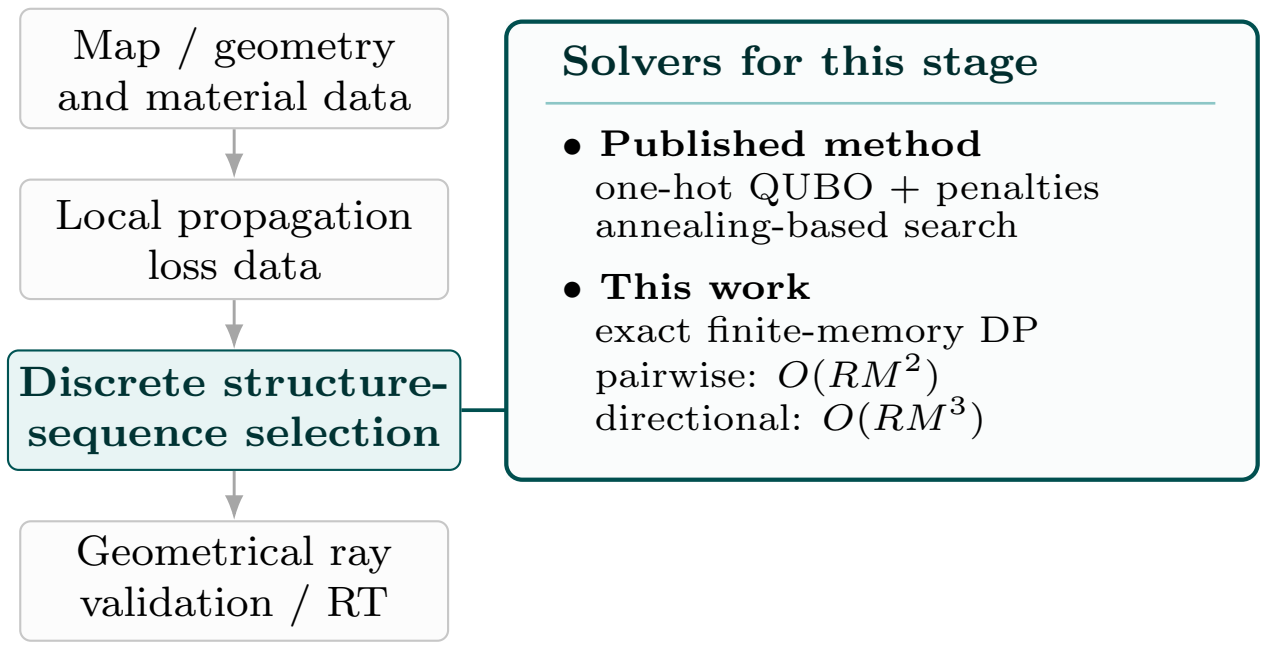

Multi-scattering radio propagation provides a concrete application.  Imai
\emph{et al.} formulated discrete sequences of scattering objects as QUBO
problems
\cite{Imai2021IEICE,Imai2022IEICE,InitialPatent2022,Imai2022}.
A representative example has $M=500$ candidate structures and $R=9$ scattering
events, hence $500\times499^8\simeq1.9\times10^{24}$ possible sequences.
NTT reports using simulated annealing for this example \cite{NTT2022}.
A 2023 NTT report describes tests of a direction-dependent formulation on
quantum-annealing hardware \cite{NTT2023Hardware}.  Subsequent work considered multiple paths
and direction-dependent losses
\cite{Fujita2024EuCAP,Fujita2024ISAP,Imai2024EuCAP,Imai2025Tutorial,DirectionalPatent2025}.
Discrete selection lies between local propagation-loss construction and
geometrical ray validation in the full workflow, as shown in
Fig.~\ref{fig:scope}.

Graph-based path search has a long history in radio propagation.  Earlier work
accelerated ray-path searches using visibility information \cite{Aguado2000};
Uchida used Dijkstra's algorithm for discrete reflection and diffraction ray
tracing (RT) \cite{Uchida2015}, and Applegate \emph{et al.} reduced a different
indoor dominant-path model to parametric shortest paths \cite{Applegate2018}.
Within the propagation-QUBO literature, NTT described minimum-loss search as
a shortest-route or sequential-search problem \cite{NTT2022}.  Novak also
identified the simplified formulation as a shortest-path problem and noted
the absence of a further complexity comparison with classical algorithms
\cite{Novak2023}.  Ordered-pair state lifting and ranked-path algorithms are
likewise established tools \cite{Winter2002,BellmanKalaba1960KBest,Eppstein1998}.

For the propagation-QUBO models, the required state depends on which parts
of a path determine subsequent costs and constraints.  Directional losses
require a longer history, while ranked-path search requires more than one
prefix per state.  In the literature surveyed, we did not find a construction
and validation of the exact finite-memory baseline covering the published
pairwise and direction-dependent models together with ranked-path search.
Here we derive that baseline from the categorical objectives, incorporate
local constraints directly, and validate it against exhaustive small-instance
solutions.  The discrete selection stage is polynomial-time solvable under
the stated input assumptions, without changing its objective.  We compare the
resulting state space with one-hot, higher-order, and quadratized encodings to
distinguish application complexity from representation resources.  The same
comparator is relevant to classical annealers, quantum annealing, and gate-based
optimizers.

Section~II develops the pairwise, direction-dependent, and exact $K$-best
dynamic programs, followed by the fixed-memory generalization.  Section~III
connects them to binary encodings and penalty constraints.  Section~IV presents
correctness tests and structural operation counts.  Section~V discusses
benchmarking and extensions beyond the fixed-memory setting.

\section{Finite-memory propagation-path models and exact dynamic programming}\label{sec:finite_memory_dp}

We count arithmetic operations on finite supplied local costs, with constant-time
cost lookup and access to state records.  Working-value or label storage
excludes input tables and path-reconstruction storage.  Constructing the costs
and enumerating feasible transitions are separate preprocessing tasks; bit
complexity also depends on the precision of the supplied numbers.

\subsection{Pairwise model and exact dynamic programming}

We first write the discrete optimization in categorical variables.
Let $V=\{1,\ldots,M\}$, with $M\ge1$, be the candidate interaction objects.  A path with
$R\ge1$ scattering events is $P=(v_1,\ldots,v_R)$ with $v_t\in V$.  Let
$c_{\rm T}(i)$ and $c_{\rm R}(i)$ be the transmitter (Tx) and receiver (Rx) boundary
costs, $c_t(i,j)$ the local cost from layer $t$ to $t+1$, and
$E_t\subseteq V\times V$ the allowed transitions.  Then
\begin{equation}
C(P)=c_{\rm T}(v_1)+\sum_{t=1}^{R-1}c_t(v_t,v_{t+1})+c_{\rm R}(v_R).
\label{eq:pairwise_cost}
\end{equation}
We minimize $C(P)$ subject to $(v_t,v_{t+1})\in E_t$.  The transmitter and
receiver are boundary objects, not members of $V$.  Here ``path'' means an
object sequence and allows revisits unless explicitly forbidden.  For example,
removing $(i,i)$ from $E_t$ forbids consecutive reuse only.  Viewing each
layer choice as a categorical variable $X_t\in V$ gives a chain of pairwise
factors, with treewidth at most one.  Performing min-sum elimination along this chain, starting from $X_1$, is equivalent to the Bellman recurrence in Eq.~\eqref{eq:pairwise_dp} \cite{Dechter1999}.

To solve Eq.~\eqref{eq:pairwise_cost}, define $D_t(j)$ as the minimum cost of a feasible partial path containing $t$
scattering objects and ending at $j$, excluding the final receiver cost.

\begin{theorem}[Pairwise propagation model]
An exact minimum-cost path can be found in
\[
O\!\left(M+\sum_{t=1}^{R-1}|E_t|\right)
\]
time, assuming the allowed transitions are iterated explicitly and local costs
are available in constant time.  The transition-processing part alone is
$O(\sum_t|E_t|)$.  If the same dense transition graph is used at every layer,
this reduces to $O(RM^2)$.
\end{theorem}

\begin{proof}
Initialize $D_1(j)=c_{\rm T}(j)$ and update
\begin{equation}
D_{t+1}(j)=\min_{i:(i,j)\in E_t}\left[D_t(i)+c_t(i,j)\right].
\label{eq:pairwise_dp}
\end{equation}
All prefixes ending at the same state $i$ have the same admissible
continuations, so retaining one cheapest prefix is sufficient.  Thus the
recurrence is exact by induction, with
$C^\star=\min_j[D_R(j)+c_{\rm R}(j)]$.  Each allowed transition is processed
once; initialization and the terminal minimum add $O(M)$ work.  Between
layers, only records used in the preceding layer need to be reset; untouched
records represent unreachable states.  The search stops if no state is
reachable.  This avoids clearing all $M$ entries at every layer and gives the
stated sparse bound.  Clearing full arrays instead costs
$O(RM+\sum_t|E_t|)$.
\end{proof}

An empty minimum is $+\infty$; if the final optimum is infinite, no feasible
path exists.  If any positive number $r\le R$ of scatterings is allowed, evaluate the receiver cost at
each admissible layer, or attach terminal edges to a receiver state.  This adds
at most $O(RM)$ boundary work if all $M$ states are scanned at every layer.
Only two DP layers are needed for the optimal value, so the working-value memory is
$O(M)$; storing predecessors for path reconstruction costs $O(RM)$.  Negative
local costs cause no difficulty because the layered graph is acyclic.

The dense no-self-transition model has $M(M-1)^{R-1}$ complete sequences.
The recurrence processes transitions instead: with explicit local cost tables,
its work is linear in the number of layer-resolved transitions, apart from
boundary terms.  A dense
pair table contains $O(M^2)$ entries per layer pair and a dense directional
triple table $O(M^3)$.  This count describes explicit tables; analytic formulas, low-rank structure,
geometric pruning, or a different input-access model may permit other
algorithms.
Reusing one table across layers reduces input storage but not the number of
Bellman updates counted here.

\subsection{Direction-dependent propagation losses}\label{sec:directional}

The later direction-dependent model requires two-object memory because its local loss depends on the incident object $i$ and outgoing segment $j\to k$ \cite{DirectionalPatent2025}.  For $R\ge2$, let
$C_{\rm init}(i,j)$ and $C_{\rm end}(i,j)$ be the boundary pair costs,
$\ell_t(i,j,k)$ the local three-object cost, $A_t\subseteq V^2$ the allowed
pairs at layers $t,t+1$ ($1\le t<R$), and $\mathcal T_t\subseteq V^3$ the allowed triples at layers $t-1,t,t+1$ ($2\le t<R$).  Then
\begin{multline}
C(P)=C_{\rm init}(v_1,v_2)
+\sum_{t=2}^{R-1}\ell_t(v_{t-1},v_t,v_{t+1})\\
+C_{\rm end}(v_{R-1},v_R).
\label{eq:directional_cost}
\end{multline}
Pair and triple restrictions should remain separate: for example, forbidding
$v_t=v_{t+1}$ is a pair condition, whereas forbidding an immediate return
$i\to j\to i$ is a triple condition (constraint $J_4$ in the later patent).

The allowed transitions between ordered-pair states are
\[
\widetilde{\mathcal T}_t
=
\{(i,j,k):(i,j)\in A_{t-1},\ (j,k)\in A_t,\
(i,j,k)\in\mathcal T_t\}.
\]

\begin{theorem}[Direction-dependent propagation model]
For $R\ge 2$, the exact minimum-cost path for Eq.~\eqref{eq:directional_cost}
can be computed by ordered-pair-state dynamic programming with total time
\[
O\!\left(
1+|A_1|+\sum_{t=2}^{R-1} |\widetilde{\mathcal T}_t|+|A_{R-1}|
\right).
\]
The bound assumes that the prefiltered lifted transitions are supplied with
constant-time access to their endpoint state records and costs.  The
transition term counts their processing, not the cost of constructing or filtering
$\widetilde{\mathcal T}_t$.  In the dense worst
case the boundary terms are $O(M^2)$ and the total is $O(RM^3)$.
\end{theorem}

\begin{proof}
Use the ordered pair $(i,j)$ as the state.  Let $D_t(i,j)$ be the minimum
cost of a feasible prefix of $t$ scattering objects ending with $(i,j)$,
excluding the terminal cost $C_{\rm end}$.  Initialize
$D_2(i,j)=C_{\rm init}(i,j)$ on $A_1$ and update
\begin{equation}
D_{t+1}(j,k)=\min_{i:(i,j,k)\in\widetilde{\mathcal T}_t}
\left[D_t(i,j)+\ell_t(i,j,k)\right].
\label{eq:directional_dp}
\end{equation}
Future costs and restrictions depend on the prefix only through its terminal
pair, so Bellman's principle applies.  The optimum is
$C^\star=\min_{(i,j)\in A_{R-1}}[D_R(i,j)+C_{\rm end}(i,j)]$.
Storing only reachable pairs and stopping when no pair is reachable gives
the stated bound from initialization, lifted transitions, and the terminal
scan.  For $R=2$ the transition sum is empty, leaving minimization of
$C_{\rm init}(i,j)+C_{\rm end}(i,j)$ over $A_1$.
\end{proof}

\subsection{Exact \texorpdfstring{$K$}{K}-best propagation paths}\label{sec:kbest}

For $K\ge1$, retain the $K$ lowest-cost distinct partial paths (prefixes) at
each DP state $s$, or all prefixes if fewer than $K$ exist.  At a cutoff tie, retain every strictly
cheaper prefix and fill the remaining slots arbitrarily from the tied prefixes.
The retained costs are denoted by $D_t^{(1)}(s)\le\cdots\le D_t^{(K)}(s)$
when $K$ prefixes exist.

\begin{proposition}[$K$-best optimal substructure]
Assume that all future feasibility conditions and incremental costs depend on
a prefix only through its current DP state.  Retaining the $K$ best distinct
prefixes per state is sufficient to recover the $K$ best distinct complete
paths, with arbitrary cutoff-tie selection and all paths returned if fewer
than $K$ exist.
\end{proposition}

\begin{proof}
For every discarded prefix $P$, there are $K$ retained prefixes at the same
state with cost no greater than that of $P$.  Any suffix feasible after $P$
is feasible after each retained prefix with the same incremental cost, giving
$K$ distinct completions no more expensive than the discarded one.
Applying this argument successively at each layer proves the claim.
\end{proof}

Candidates can be processed one at a time using a max-heap: a data structure
that keeps the most expensive retained candidate at its top.  Each destination
stores at most $K$ labels, each containing a cost and a path-reconstruction
pointer.  Until the heap is full, every candidate is inserted.  Once full,
a candidate whose cost is no smaller than the maximum is rejected; a cheaper
one replaces the most expensive retained label.  With constant-size label records and constant-time cost comparisons,
the worst-case update cost is $O(\log(K+1))$ per candidate, including $K=1$.
Terminal costs are added before the final global top-$K$ selection.  Using the
same sparse-state conventions as above gives
\[
O\!\left(K\left(M+\sum_t|E_t|\right)\log(K+1)\right)
\]
time and $O(KM)$ working-label storage for the pairwise model.  For the lifted
directional model of Sec.~\ref{sec:directional}, the corresponding bounds are
\[
O\!\left(1+|A_1|
+K\!\left[\sum_{t=2}^{R-1}|\widetilde{\mathcal T}_t|
+|A_{R-1}|\right]\log(K+1)\right)
\]
and $O(KM^2)$ working-label storage in the dense state space.
Each allowed initial pair contributes one prefix, so initialization costs
$O(1+|A_1|)$.  Heaps containing up to $K$ labels are needed only for
extensions and the final top-$K$ selection.  Straightforward
backpointers use $O(KRM)$ and $O(KRM^2)$ storage, respectively, and explicitly
writing up to $K$ length-$R$ paths costs $O(KR)$.  Equal costs can be resolved
by a fixed candidate-insertion order.  The bound does not require comparisons
of complete paths.  These bounds describe this heap implementation, not a lower bound on
ranked-path computation.  General $k$-shortest-path algorithms can give sharper
bounds \cite{Eppstein1998}.

The original patent excludes previously found complete paths and solves again
\cite{InitialPatent2022}.  The $K$-best DP instead returns ranked candidates
in one forward computation on the same finite-memory graph.  Their later
geometrical validation is a separate step.

\subsection{Fixed finite-memory generalization}\label{sec:fixed_memory}

Both recursions extend to costs and constraints that depend on at most $p+1$
consecutive objects, where $p$ is fixed independently of the problem size.

\begin{theorem}[Fixed-memory propagation model]
For fixed $p\ge1$, exact optimization is possible by dynamic programming in
$O(RM^{p+1})$ time and $O(M^p)$ working-value memory in the dense worst case,
assuming constant-time evaluation of the local cost and feasibility of
each state extension.
\end{theorem}

\begin{proof}
For $t\ge p$, use the final $p$ objects as the state;
there are at most $M^p$ such states and at most $M$ extensions per state.  The
first $p-1$ layers use shorter histories.  Because all future costs and
constraints depend only on this state and the next choice, Bellman's recursion
is exact.
\end{proof}

The bound is polynomial in $M$ and $R$ for fixed $p$, not uniformly in $p$.
A rule forbidding every revisit generally requires the direct state to track
the visited set.  Full ray geometry may also require history that grows with
the path.  Section~V discusses what can, and cannot, be inferred when this
fixed-memory description no longer applies.

\section{Binary encodings, quantum solvers, and constraints}

The classical state space is determined by the application model, before a
binary encoding or solver is chosen.  The propagation formulations were developed for annealing-based
optimization, including classical implementations \cite{NTT2022,Novak2023}.
The same cost Hamiltonians can also be used by QAOA and other gate-based
optimizers \cite{Blekos2024QAOA,DiezValle2026QAQAOA,Glos2022SpaceEff}.
Alternative encodings, constraint-preserving mixers \cite{Hadfield2019Alternating},
and higher-order cost implementations can change qubit and circuit resources.  Provided that the
same constrained application problem is represented, they leave its
categorical DP baseline unchanged.  We first establish the one-hot
correspondence and then compare representation resources.

\subsection{One-hot and higher-order encodings}

The original propagation QUBO encodes the pairwise problem of Sec.~\ref{sec:finite_memory_dp} with one-hot variables.  The
published variables $q_{ik}$ select object $i$ at scattering index $k$, and
$d_{Ti}$, $d_{ij}$, and $d_{iR}$ supply the corresponding boundary and pair
weights \cite{InitialPatent2022}.  The dynamic program of Sec.~\ref{sec:finite_memory_dp} solves this
constrained problem directly; agreement with a penalty-QUBO ground state
requires the penalties to enforce feasibility.

Let $q=(q_{it})$ denote the complete binary assignment, with $q_{it}\in\{0,1\}$; $q_{it}=1$ selects object $i$ at layer $t$.  The one-hot constraints are
\begin{equation}
\sum_{i=1}^{M}q_{it}=1,\qquad t=1,\ldots,R.
\label{eq:onehot}
\end{equation}
Each feasible one-hot assignment selects a unique sequence
$P=(v_1,\ldots,v_R)$, and conversely.  The unpenalized pairwise objective is
\begin{align}
L_{\rm pair}(q)
={}&\sum_i c_{\rm T}(i)q_{i1}
+\sum_{t=1}^{R-1}\sum_{i,j}c_t(i,j)q_{it}q_{j,t+1}\notag\\
&+\sum_i c_{\rm R}(i)q_{iR}.
\label{eq:binary_pair_objective}
\end{align}

\begin{proposition}[One-hot/path equivalence]
Under Eq.~\eqref{eq:onehot}, the map $q\leftrightarrow P$ is one-to-one and
$L_{\rm pair}(q(P))=C(P)$.  If the same local feasibility conditions are
imposed in both representations, their constrained optima coincide.
\end{proposition}

\begin{proof}
At each layer exactly one $q_{it}$ is nonzero, so the three sums in
Eq.~\eqref{eq:binary_pair_objective} retain exactly the boundary and pair
terms of Eq.~\eqref{eq:pairwise_cost}.  The one-hot map is bijective, and the
same local restrictions therefore define the same feasible set.
\end{proof}

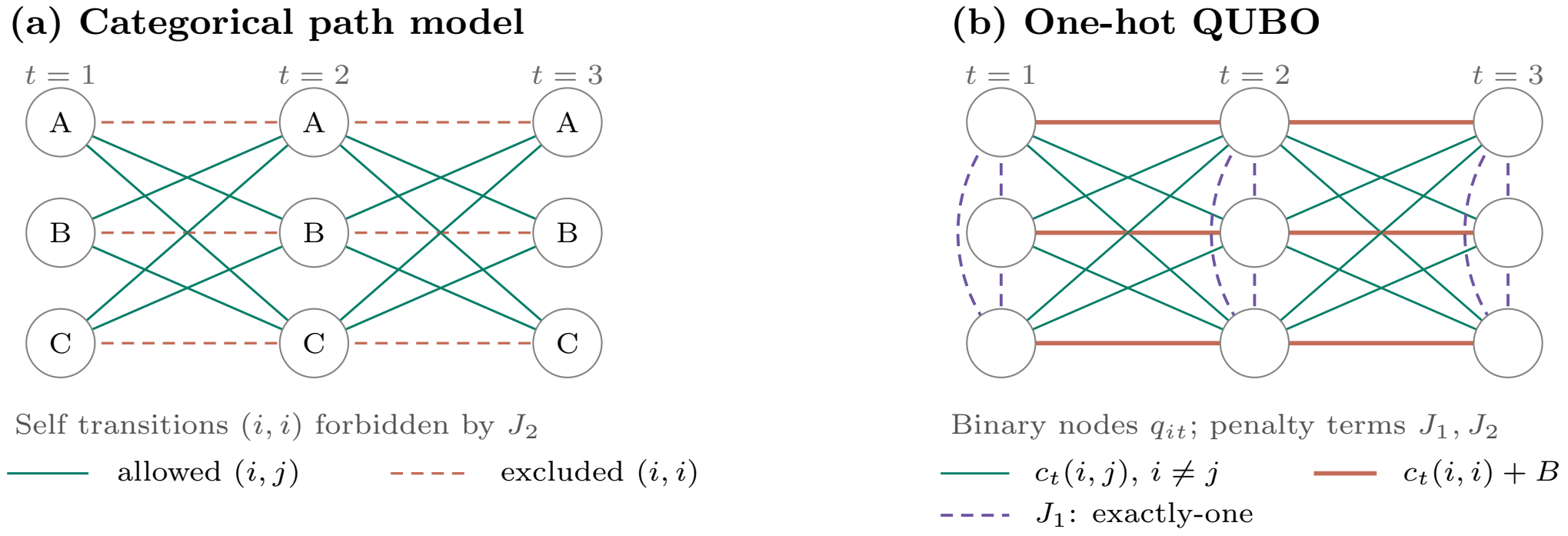
\begin{figure*}[t]
\centering
\begin{tikzpicture}[x=1cm,y=1cm,baseline=(current bounding box.center)]
  \definecolor{edgegreen}{RGB}{6,126,104}
  \definecolor{forbidden}{RGB}{195,107,87}
  \definecolor{penaltypurple}{RGB}{110,86,162}
  \tikzset{catnode/.style={circle,draw=black!48,fill=white,
      minimum size=5.9mm,inner sep=0pt,font=\scriptsize},
    bitnode/.style={circle,draw=black!48,fill=white,
      minimum size=5.9mm,inner sep=0pt},
    allowed/.style={draw=edgegreen,line width=0.56pt},
    removed/.style={draw=forbidden,densely dashed,line width=0.62pt},
    cost/.style={draw=edgegreen,line width=0.54pt},
    jtwo/.style={draw=forbidden,line width=1.07pt},
    jone/.style={draw=penaltypurple,densely dashed,line width=0.72pt}}
  \node[font=\small\bfseries,anchor=west] at (0.30,3.90) {(a) Categorical path model};
  \node[font=\small\bfseries,anchor=west] at (8.40,3.90) {(b) One-hot QUBO};
  \foreach \t in {0,1}{
    \pgfmathsetmacro{\leftx}{0.86+2.18*\t}
    \pgfmathsetmacro{\rightx}{0.86+2.18*(\t+1)}
    \foreach \i in {0,1,2}{
      \pgfmathsetmacro{\lefty}{3.06-0.95*\i}
      \foreach \j in {0,1,2}{
        \pgfmathsetmacro{\righty}{3.06-0.95*\j}
        \ifnum\i=\j
          \draw[removed] (\leftx,\lefty) -- (\rightx,\righty);
        \else
          \draw[allowed] (\leftx,\lefty) -- (\rightx,\righty);
        \fi
      }
    }
  }
  \foreach \t in {0,1,2}{
    \pgfmathsetmacro{\x}{0.86+2.18*\t}
    \node[catnode] at (\x,3.06) {A};
    \node[catnode] at (\x,2.11) {B};
    \node[catnode] at (\x,1.16) {C};
    \pgfmathtruncatemacro{\layer}{\t+1}
    \node[font=\scriptsize,text=black!60] at (\x,3.47) {$t=\layer$};
  }
  \foreach \t in {0,1}{
    \pgfmathsetmacro{\leftx}{8.95+2.18*\t}
    \pgfmathsetmacro{\rightx}{8.95+2.18*(\t+1)}
    \foreach \i in {0,1,2}{
      \pgfmathsetmacro{\lefty}{3.06-0.95*\i}
      \foreach \j in {0,1,2}{
        \pgfmathsetmacro{\righty}{3.06-0.95*\j}
        \ifnum\i=\j
          \draw[jtwo] (\leftx,\lefty) -- (\rightx,\righty);
        \else
          \draw[cost] (\leftx,\lefty) -- (\rightx,\righty);
        \fi
      }
    }
  }
  \foreach \t in {0,1,2}{
    \pgfmathsetmacro{\x}{8.95+2.18*\t}
    \draw[jone] (\x,3.06) -- (\x,2.11);
    \draw[jone] (\x,2.11) -- (\x,1.16);
    \draw[jone] (\x,3.06) to[bend right=42] (\x,1.16);
  }
  \foreach \t in {0,1,2}{
    \pgfmathsetmacro{\x}{8.95+2.18*\t}
    \foreach \i in {0,1,2}{
      \pgfmathsetmacro{\y}{3.06-0.95*\i}
      \node[bitnode] at (\x,\y) {};
    }
    \pgfmathtruncatemacro{\layer}{\t+1}
    \node[font=\scriptsize,text=black!60] at (\x,3.47) {$t=\layer$};
  }
  \node[font=\scriptsize,anchor=west,text=black!68] at (0.35,0.44)
    {Self transitions $(i,i)$ forbidden by $J_2$};
  \node[font=\scriptsize,anchor=west,text=black!68] at (8.40,0.44)
    {Binary nodes $q_{it}$; penalty terms $J_1,J_2$};
  \draw[allowed] (0.40,0.04) -- (1.10,0.04);
  \node[font=\scriptsize,anchor=west] at (1.23,0.04) {allowed $(i,j)$};
  \draw[removed] (3.70,0.04) -- (4.40,0.04);
  \node[font=\scriptsize,anchor=west] at (4.53,0.04) {excluded $(i,i)$};
  \draw[cost] (8.43,0.04) -- (9.02,0.04);
  \node[font=\scriptsize,anchor=west] at (9.12,0.04) {$c_t(i,j)$, $i\ne j$};
  \draw[jtwo] (11.64,0.04) -- (12.18,0.04);
  \node[font=\scriptsize,anchor=west] at (12.29,0.04) {$c_t(i,i)+B$};
  \draw[jone] (8.43,-0.32) -- (9.02,-0.32);
  \node[font=\scriptsize,anchor=west] at (9.12,-0.32) {$J_1$: exactly-one};
\end{tikzpicture}
\caption{Categorical and one-hot views of the same pairwise model,
illustrated with $M=3$ candidate structures (A, B, C) and $R=3$ scattering
layers. (a) Each layer is \emph{one} categorical variable $X_t$ with three
possible labels. Solid green edges show allowed $i\ne j$ transitions;
dashed edges show excluded $(i,i)$ transitions. The state-expanded drawing
is distinct from the categorical \emph{factor graph}, which is a chain of
treewidth one. (b) Each object-layer pair corresponds to one binary bit
$q_{it}$. Dashed purple intra-layer $J_1$ couplings form exactly-one cliques.
Green interlayer couplings represent $c_t(i,j)$ for $i\ne j$, and solid red
same-index couplings have the \emph{combined} coefficient $c_t(i,i)+B$ from
the objective and $B J_2=B\sum_{t,i}q_{it}q_{i,t+1}$. These lines represent
undirected QUBO interactions, not allowed routes.}
\label{fig:encoding_density}
\end{figure*}

The one-hot expansion also changes the apparent graph structure.  For a positive penalty coefficient $A$, the standard penalty
\begin{equation}
A\left(1-\sum_i q_{it}\right)^2
=A\left(1-\sum_i q_{it}+2\sum_{i<j}q_{it}q_{jt}\right)
\label{eq:onehot_penalty_expansion}
\end{equation}
forms a clique among the $M$ bits of a layer even though they represent one
categorical variable. For the no-consecutive-repetition condition, write
$BJ_2(q)=B\sum_{t=1}^{R-1}\sum_i q_{it}q_{i,t+1}$ with $B>0$.
In the resulting QUBO, this penalty adds to the \emph{same} binary-pair
coefficient as the diagonal objective term $c_t(i,i)q_{it}q_{i,t+1}$:
the effective coefficient is $c_t(i,i)+B$, not a separate edge.
Figure~\ref{fig:encoding_density} compares the state-expanded categorical
picture with the underlying binary interaction graph.

The directional cost written with one-hot variables is
\begin{align}
L_{\rm dir}(q)
={}&\sum_{i,j} C_{\rm init}(i,j)q_{i1}q_{j2}\notag\\
&+\sum_{t=2}^{R-1}\sum_{i,j,k}
\ell_t(i,j,k)q_{i,t-1}q_{jt}q_{k,t+1}\notag\\
&+\sum_{i,j}C_{\rm end}(i,j)q_{i,R-1}q_{jR}.
\label{eq:binary_directional_objective}
\end{align}
Under the one-hot constraints this equals Eq.~\eqref{eq:directional_cost} for
the selected path.  The published formulation quadratizes the cubic binary
objective for QUBO use \cite{DirectionalPatent2025}; the ordered-pair DP uses
the three-object cost directly, so quadratization auxiliaries are not part of
the path state.

The resulting polynomial is an instance of higher-order binary optimization
(HOBO), also called higher-order unconstrained binary optimization (HUBO) or
polynomial unconstrained binary optimization (PUBO).  A two-local solver may
quadratize it with auxiliary bits and consistency penalties
\cite{BorosHammer2002,Nagies2025PUBO}.  Alternatively, an $M$-valued
state can be stored in $b=\lceil\log_2M\rceil$ label bits rather than $M$
one-hot bits.  A generic pair factor can then have degree up to $2b$ and a
triple factor up to $3b$; invalid labels also require handling when $M$ is not a
power of two \cite{Glos2022SpaceEff}.  For pairwise categorical objectives, domain-wall encoding provides another
two-body option \cite{Chancellor2019}.

These encoding and quadratization choices retain the same candidate objects
and hence the same categorical DP.  A dense pair table still contains $O(M^2)$
independent values and a dense triple table $O(M^3)$.  By contrast, the
``quantum-bit reduction'' in the later patent aggregates
scattering-surface variables into structure-level candidates and is therefore
an application-level state reduction \cite{ClusterRayPatent2025}.

For memory order $p$, a generic local factor contains $p+1$ $M$-valued
variables.  With $b=\lceil\log_2M\rceil$ as above, Table~\ref{tab:resource_accounting}
lists the dense asymptotic counts for the categorical model, one-hot encoding,
compact binary labels, and a quadratized QUBO.  These are logical representation
counts, not physical-qubit embedding counts.

\begin{table*}[t]
\centering
\small
\setlength{\tabcolsep}{8pt}
\renewcommand{\arraystretch}{1.18}
\caption{Dense representation sizes for a fixed-memory factor of order $p$.
The pairwise model has $p=1$ and the directional model $p=2$.  For compact
binary labels, the monomial count is a worst-case bound after assigning values
to unused binary labels.}
\label{tab:resource_accounting}
\begin{tabular}{@{}p{0.15\textwidth}@{\hspace{12pt}}p{0.11\textwidth}@{\hspace{12pt}}p{0.17\textwidth}@{\hspace{12pt}}p{0.47\textwidth}@{}}
\toprule
\raggedright Representation & \centering Logical bits & \raggedright Local arity / degree & \raggedright Dense representation and exact DP baseline \tabularnewline
\midrule
\raggedright Categorical model & \centering None & \raggedright Factor arity $p+1$ & \raggedright $O(RM^{p+1})$ explicit factor entries; separator state count $M^p$ and exact DP time $O(RM^{p+1})$ \tabularnewline
\raggedright One-hot binary form & \centering $RM$ & \raggedright Objective: $p+1$; one-hot penalty: 2 & \raggedright $O(RM^{p+1})$ local objective coefficients plus $O(RM^2)$ intra-layer penalty couplings; same categorical DP baseline \tabularnewline
\raggedright Compact binary-label HOBO & \centering $Rb$ & \raggedright At most $(p+1)b$ & \raggedright At most $O(R2^{(p+1)b})=O(RM^{p+1})$ generic multilinear coefficients, plus invalid-label handling; same categorical DP baseline \tabularnewline
\raggedright Quadratized QUBO & \centering Encoding bits + auxiliaries & \raggedright 2 & \raggedright Auxiliary count, couplings, and penalty scales depend on the quadratization; the underlying categorical separator is unchanged \tabularnewline
\bottomrule
\end{tabular}
\end{table*}

At the published $M=500$, $R=9$ scale, one-hot encoding uses 4500 logical bits,
whereas compact 9-bit labels use 81.  The generic pair table nevertheless has
$500^2=2.5\times10^5$ values; an exact polynomial on two 9-bit labels may contain
up to $2^{18}=262{,}144$ multilinear coefficients.  One-hot penalties add
$9\binom{500}{2}=1{,}122{,}750$ intra-layer couplings, in addition to
$8\times500\times499=1{,}996{,}000$ allowed cross-layer transitions in the
no-self-transition example.  Penalties for forbidden transitions can add
further couplings, so these are not complete QUBO coupling counts.  These representation counts do not measure classical running time.  Runtime
comparisons require the encoded solver and categorical DP to solve common
instances.

\subsection{Penalties and hard constraints}

Let $L(q)$ be the unpenalized binary objective and let $J_\mu(q)\ge0$
measure violation of constraint $\mu$, vanishing when that constraint is
satisfied.  Positive weights $\lambda_\mu$ define the penalized energy
$H(q)=L(q)+\sum_\mu\lambda_\mu J_\mu(q)$.
The DP instead deletes infeasible
states and transitions, so no penalty tuning is required.  The two formulations agree when every QUBO ground state is feasible.  The DP
does not minimize an arbitrarily weighted penalty Hamiltonian whose ground
state violates the intended constraints.  Sensitivity of the propagation
QUBO to objective/constraint weights has been studied explicitly
\cite{Fujita2023IEICE,Fujita2023ISAP}.

\begin{proposition}[A simple sufficient penalty bound]
Let $L(q)$ be the unpenalized objective, let $P(q)\ge 0$ be a penalty
function with $P(q)=0$ exactly on the intended feasible set and $P(q)\ge 1$ on
every infeasible assignment, and suppose a lower bound $L_{\min}$ on $L(q)$ over all binary assignments
and a feasible solution of objective value $U$ are known.  Then every ground
state of
$H_\lambda(q)=L(q)+\lambda P(q)$
is feasible whenever
$\lambda>U-L_{\min}$.
\end{proposition}

\begin{proof}
Every infeasible assignment satisfies
$H_\lambda(q)\ge L_{\min}+\lambda>U$,
whereas the known feasible solution has energy $U$.  Hence no infeasible
assignment can be a ground state.
\end{proof}

If $L(q)\ge0$ for all binary assignments, one may take $L_{\min}=0$; a
penalty larger than a known feasible path cost is then sufficient, although
usually conservative.  For a quadratized higher-order model, the auxiliary
consistency constraints must also be enforced correctly
\cite{DirectionalPatent2025}.

For the published propagation constraints, this equivalence can be made
explicit in the state graph.  Table~\ref{tab:constraint_mapping} summarizes
$J_1$--$J_4$ from JP2025002939A \cite{DirectionalPatent2025} and their direct
DP implementation.  All four are local in the appropriate state; the patent's
scattering count $N$ is our $R$.  The patent treats $J_4$ as optional for the
direction-dependent model.

\begin{table*}[t]
\centering
\small
\setlength{\tabcolsep}{9pt}
\renewcommand{\arraystretch}{1.16}
\caption{Representative published QUBO constraints and their direct treatment in the path-state formulation.}
\label{tab:constraint_mapping}
\begin{tabular}{@{}p{0.09\textwidth}@{\hspace{12pt}}p{0.34\textwidth}@{\hspace{12pt}}p{0.49\textwidth}@{}}
\toprule
\centering Constraint & \raggedright Published interpretation & \raggedright Direct DP representation\tabularnewline
\midrule
\centering $J_1$ & \raggedright Exactly $N$ scatterings and one selected plate at each scattering index & \raggedright One state label per layer; path length fixes the scattering count\tabularnewline
\centering $J_2$ & \raggedright Do not scatter consecutively at the same plate & \raggedright Remove self transitions $(i,i)$ from the allowed pair set\tabularnewline
\centering $J_3$ & \raggedright Tx and Rx appear only as the path start and end & \raggedright Represent Tx/Rx by source/terminal costs or dedicated source/sink nodes\tabularnewline
\centering $J_4$ & \raggedright Do not immediately travel back and forth between two structures & \raggedright Remove triples $(i,j,i)$ in the ordered-pair lifted model\tabularnewline
\bottomrule
\end{tabular}
\end{table*}

\section{Validation and scaling}

We tested the recurrences against exhaustive enumeration on small instances.
The structural operation counts are evaluated separately.
For the pairwise model, the complete top-10 lists matched those from
exhaustive path enumeration in all 200 random tests.  For the directional model, pair and triple feasibility were
kept separate; the top-10 lists matched exhaustive enumeration in all 100 random tests.  We also enumerated all $2^{MR}$ binary assignments
for 30 small pairwise penalty-QUBO instances with $M,R\le3$; every ground
state was feasible and attained the constrained optimum obtained by
exhaustive path enumeration under the sufficient penalty choice above.  The public validation scripts (see Data Availability) use integer-valued
costs.  The cost sums in these small tests are exactly representable in the
arithmetic used by the reference code.

The reference programs prioritize correctness and readability.  Their top-$K$ routines explicitly build candidate lists and copy path tuples.
They sort candidates by cost, resolving ties by comparing object labels from
the transmitter onward.  They therefore do not use the streaming-heap implementation analyzed in
Sec.~II.  The array-based pairwise routine also clears full state arrays each
layer, and vectorized dense routines use additional temporary arrays.  The
stated working-value bounds describe the DP, not the peak memory of these
reference implementations.

The validation code was drafted and debugged with OpenAI ChatGPT assistance,
as detailed in the Acknowledgments.

Table~\ref{tab:pairwise_prelim} compares complete-sequence counts with Bellman
transition counts for a dense no-self-transition model with $R=9$.  It is an
operation-count comparison, not a timing benchmark.

\begin{table}[t]
\centering
\setlength{\tabcolsep}{10pt}
\renewcommand{\arraystretch}{1.08}
\caption{Candidate count and Bellman transition count for a dense no-self-transition pairwise model with $R=9$.}
\label{tab:pairwise_prelim}
\begin{tabular}{rrr}
\toprule
$M$ & Candidate sequences & DP transitions\\
\midrule
10   & $4.30\times 10^8$    & 720\\
50   & $1.66\times 10^{15}$ & 19,600\\
100  & $9.23\times 10^{17}$ & 79,200\\
200  & $4.92\times 10^{20}$ & 318,400\\
500  & $1.92\times 10^{24}$ & 1,996,000\\
1000 & $9.92\times 10^{26}$ & 7,992,000\\
\bottomrule
\end{tabular}
\end{table}

The public sources specify model equations, constraints, benchmark sizes, and
reported results, but we did not locate the complete propagation-loss matrices
for the principal examples \cite{NTT2022,Novak2023}.  The synthetic tests therefore check the mathematical model class, not a
reconstruction of a published annealing-based computation.  A wall-clock
comparison would require the original matrices or a public generator.

\section{Discussion and conclusions}

With explicit local costs and fixed memory, the published propagation-path
models admit exact optimization with dense bounds polynomial in the candidate
count and linear in the scattering count.  The construction connects these
objectives to a classical baseline for optimal and ranked paths, with local
constraints imposed directly.

A comparison with enumeration or a generic QUBO solver alone does not
establish an advantage over this DP.  Encodings and mixers affect quantum
resources \cite{Blekos2024QAOA,DiezValle2026QAQAOA,Glos2022SpaceEff,Chancellor2019},
but classical comparisons must exploit the same application structure
\cite{Koch2026QOBLIB}.  Exact $K$-best lists also provide reference costs;
they neither reproduce a solver's sampling distribution nor rank candidates
outside the computed list.

Increasing the memory order multiplies the dense state and transition bounds
by $M$ for each additional object retained.  At $M=500$, moving from $p=2$
to a hypothetical four-object factor ($p=3$) raises the state bound per layer
from $2.5\times10^5$ to $1.25\times10^8$, and the transition bound from
$1.25\times10^8$ to $6.25\times10^{10}$, before pruning.  This is still
polynomial for fixed $p$, and the explicit local cost table grows with the
transition count.  These bounds quantify dense storage and work, not runtime
or classical hardness.

For an illustrative nonlocal extension, require exactly $R$ scattering
objects and forbid every revisit, rather than only the local repetitions in
Table~\ref{tab:constraint_mapping}.  A direct pairwise DP stores the visited
set $S\subseteq V$ and last object $j\in S$.  For $R=M$, subset DP has upper
bounds $O(M^2 2^M)$ in time and $O(M2^M)$ in storage \cite{HeldKarp1962}.
Hardness follows separately: setting $R=M$, all costs to zero, and $E_t=E$
for an arbitrary directed graph $(V,E)$ gives directed Hamiltonian-path
feasibility, which is NP-complete \cite{Karp1972}.  The physical justification
of the added rule is a separate question; this reduction does not establish
hardness for geometrically restricted propagation instances.

This hardness result lets $R$ grow with $M$, not remain fixed at nine.
For short-path feasibility, color-coding exploits $R$ as a parameter, with
exponential dependence on $R$ but polynomial dependence on graph size
\cite{Alon1995ColorCoding}.  Larger states in one DP construction therefore
do not locate a threshold for quantum advantage.  Polynomial solvability
does not exclude a quantum speedup, just as NP-hardness does not imply one.

Geometrical ray validation remains outside this analysis.  A low-loss
sequence can fail that test \cite{Imai2017Survey,ClusterRayPatent2025},
requiring candidates beyond a chosen top-$K$ list.  Our bounds cover neither
this additional search nor full ray tracing or propagation-loss construction.

Future benchmarks should vary memory order and scattering count, adding
nonlocal constraints when physically justified.  Each extension needs an
appropriate classical comparator and common inputs, feasibility rules, and
output tasks: a best path, a ranked list, or approximate candidates.  Solver
resources and time-to-solution should be separated from cost construction,
encoding, and ray validation; QUBO-matrix generation can itself be costly
\cite{Fujita2024ISAP}.  Our tests and operation counts provide no wall-clock
comparison.  They establish the reference for the published models, while
extensions require their classical structure to be assessed again.

\begin{acknowledgments}
This work was partially supported by the New Energy and Industrial Technology Development Organization (NEDO), Japan (No. JPNP20017), JST COI-NEXT (No. JPMJPF2014), and MEXT Q-LEAP (No. JPMXS0120319794).  OpenAI ChatGPT (accessed October 2026) assisted with literature searching and
synthesis, checks of mathematical derivations, manuscript drafting and editing,
and validation-code drafting and debugging.  H. Ueda
specified the scientific questions, models, constraints, literature targets,
and validation criteria.  Generated code was checked against exhaustive
small-instance enumeration.  H. Ueda reviewed the AI-assisted materials. The scientific claims,
calculations, references, code, and final text remain the responsibility
of the authors.
\end{acknowledgments}

\section*{Data Availability}
The reference code, synthetic-instance generators, validation scripts,
and records are publicly available at
\href{https://github.com/ueda1984/propagation-dp-baselines/tree/a3e3147a81213e50ad9eab0a511fcd651e68cbce}
{GitHub revision \texttt{a3e3147a8121}}
(software version 0.32.0, BSD 3-Clause license) \cite{Ueda2026PropagationDPCode}.  The tests use
synthetic local costs; complete propagation-loss matrices from the
published examples were not available to us and were not used.  The structural
counts are given in Table~\ref{tab:pairwise_prelim}.

\setlength{\bibsep}{-1.2pt}
\bibliography{references_v0_34,references_v0_35_additions}

\end{document}